\documentclass[11pt,letterpaper]{article}

\usepackage[margin=1in]{geometry}
\usepackage[T1]{fontenc}
\usepackage{lmodern}
\usepackage{microtype}
\usepackage{algorithm}
\usepackage{algpseudocode}
\usepackage{tikz}
\usetikzlibrary{decorations.pathreplacing}
\definecolor{lineX}{RGB}{0,114,178}
\definecolor{lineZ}{RGB}{213,94,0}
\definecolor{lineI}{RGB}{110,110,110}
\usepackage{amsmath,amsfonts,amssymb}
\usepackage{amsthm}
\usepackage{mathtools}
\usepackage{physics}
\usepackage{orcidlink}
\hypersetup{hidelinks}
\usepackage{array}
\usepackage{float}
\usepackage{cite}

\usepackage{authblk}
\usepackage[font=normalsize]{caption}

\newcommand{\Id}{{\rm 1\hspace{-0.9mm}l}}

\newcommand{\C}{\ensuremath{\mathbb{C}}}
\newcommand{\R}{\ensuremath{\mathbb{R}}}
\newcommand{\ketV}[1]{\ensuremath{|#1\rangle\!\rangle}}
\newcommand{\braV}[1]{\ensuremath{\langle\!\langle#1|}}
\newcommand{\ketbraV}[2]{\ensuremath{\ketV{#1}\!\braV{#2}}}
\newcommand{\projV}[1]{\ensuremath{\ketbraV{#1}{#1}}}

\newtheorem{theorem}{Theorem}
\newtheorem{corollary}[theorem]{Corollary}
\newtheorem{proposition}[theorem]{Proposition}

\usepackage{enumitem}

\newtheorem{lemma}[theorem]{Lemma}
\numberwithin{equation}{section}

\newcommand{\Z}{\ensuremath{\mathbb{Z}}}
\DeclareMathOperator{\diag}{diag}
\DeclareMathOperator{\vspan}{span}
\newcommand{\eps}{\varepsilon}
\newcommand{\ee}[1]{e^{i #1}}

\newcommand{\Q}{\ensuremath{\mathbb{Q}}}
\newcommand{\E}{\ensuremath{\mathbb{E}}}
\DeclareMathOperator{\BC}{BC}
\newcommand{\TN}{T^{\otimes N}}
\newcommand{\ZTN}{(ZT)^{\otimes N}}
\newcommand{\Rbar}{\overline{R}}
\newcommand{\Gy}{G_{y}}
\newcommand{\gp}{\beta_{+}}
\newcommand{\gm}{\beta_{-}}
\newcommand{\eI}{e_{\mathrm{I}}}
\newcommand{\eII}{e_{\mathrm{II}}}

\makeatletter
\newcommand{\assm}[2]{\textup{(A#1)}\def\@currentlabel{\textup{(A#1)}}\label{#2}}
\makeatother

\title{Fidelity estimation of $T$-gate networks with stabilizer operations}

\author[1,2]{Adam B\'ilek\,\orcidlink{0000-0001-8380-5338}\thanks{Corresponding author: Adam B\'ilek (e-mail: adam.bilek@vsb.cz).}}
\author[2]{Paulina Lewandowska\,\orcidlink{0000-0003-1564-7782}}
\author[2]{Ryszard Kukulski\,\orcidlink{0000-0002-9171-1734}}
\author[3]{{\L}ukasz Pawela\,\orcidlink{0000-0002-0476-7132}}
\author[3]{Zbigniew Pucha{\l}a\,\orcidlink{0000-0002-4739-0400}}
\author[2]{Marek Lampart\,\orcidlink{0000-0001-6349-8553}}
\affil[1]{Department of Applied Mathematics, Faculty of Electrical Engineering and Computer Science, VSB--Technical University of Ostrava, 17.~listopadu 2172/15, 708~33~Ostrava, Czech~Republic}
\affil[2]{IT4Innovations, VSB--Technical University of Ostrava, 17.~listopadu 2172/15, 708~33~Ostrava, Czech~Republic}
\affil[3]{Institute of Theoretical and Applied Informatics, Polish Academy of Sciences, Ba{\l}tycka 5, 44-100 Gliwice, Poland}
\date{December 11, 2026}

\begin{document}
\maketitle

\begin{abstract}

    In fault-tolerant architectures based on injected magic states, non-Clifford $T$ gates can dominate resource costs and
    logical errors, and their errors may be coherent, correlated between uses, and carried from one use to the next by a
    quantum memory. In this work, we treat the $N$
    uses of a noisy $T$ gate as a quantum network and quantify them by a single number, the fidelity $F$ compared with $N$ ideal
    $T$ gates. We introduce a randomized routing protocol with random Clifford twirls that
    estimates $F$ with perfect stabilizer operations, final measurements and three qubits by sending each twirled use
    through a randomly chosen qubit. We prove that its estimator is unbiased and needs
    $\lceil 4\ln(2/\lambda)/\varepsilon^2\rceil$ runs for precision $\varepsilon$ and failure probability $\lambda$,
    independently of $N$, and that this is optimal up to a constant factor even for procedures with arbitrary quantum
    operations, adaptivity and quantum memory. We also extend the analysis to Pauli noise in the tester.
\end{abstract}

\section{Introduction}\label{sec:intro}

Fault-tolerant quantum computers built on the Clifford+$T$ gate set treat the two kinds of gates very differently.
Clifford gates act on encoded qubits through transversal operations or lattice surgery~\cite{Litinski2019}, and the
code suppresses their errors. Since no code that detects single-qubit errors has a universal set of transversal
gates~\cite{EastinKnill2009}, these architectures supply the $T$ gate by other means: a magic state is prepared at the physical level, injected into the code, possibly purified by distillation~\cite{BravyiKitaev2005} or
cultivation~\cite{Gidney2024}, and consumed by gate teleportation; early fault-tolerant architectures inject
non-Clifford rotations without distillation~\cite{Akahoshi2024}. The $T$ gate is thus the costly operation and, unless
its magic states are purified extensively, the least reliable one. The injection and the factory are complex physical
processes, so the errors of the gate may be coherent, correlated between uses, and carried from one
use to the next by a memory in the hardware. A test of a single use, extrapolated to independent copies, then says little
about a computation that uses the gate many times.

In this work we therefore assess all uses at once. We describe $N$ uses of a noisy $T$ gate within one computation as one quantum
network $R$~\cite{CDP}, which may carry memory from one use to the next, and measure its quality by the fidelity $F(R)$
with the ideal network $\TN$. If every use is surrounded by random
Clifford gates, a procedure we call a twirl, then in any experiment built from these $N$ uses and ideal stabilizer operations with
measurements only at the end, including every such Clifford+$T$ computation on any number of qubits that consumes the same network $R$, not
merely as many $T$ gates in the same order, the probability of any event differs from its ideal value by at most
$1-F(R)$. This motivates a modular approach to verification: classical simulation~\cite{AaronsonGottesman2004}
predicts the ideal stabilizer part, and $F(R)$ bounds the contribution of the non-Clifford resource; a complete
guarantee would also need a composable error bound for the implemented stabilizer operations, which we do not provide.
The twirl is essential,
since a small coherent over-rotation shifts outcome probabilities by much more than $1-F(R)$, and cheap: it consists
of $X$, $Z$ and $S$, and a fault-tolerant computer tracks its Pauli part in software~\cite{Knill2005}.

To estimate $F(R)$, the tester prepares stabilizer states, applies Clifford gates and measures in the computational
basis only at the end of a run, using few qubits, and we assume that these operations are perfect. As in the model of
Bravyi and Kitaev~\cite{BravyiKitaev2005}, only the non-Clifford resource is noisy. This describes the logical level of
the architectures above, most directly of those that inject $T$ gates with little purification, and the rest of the
model has a natural meaning there too. Sending a qubit of the tester through a use of the gate means choosing which
logical qubit consumes the next magic state. The measurements and corrections inside the teleportation belong to the gate under test, not to the tester. Logical qubits are scarce. For computations with many more $T$ gates than logical qubits, a tester that retains a
separate qubit for each use would introduce a large qubit overhead. Our protocol uses three logical tester qubits
independently of $N$; injection ancillas, factories and error correction are not counted. With an isolated factory and a
suitable control interface, the errors of a magic state reach only the qubit that consumes it and the factory learns
nothing about the random choices of the tester, as assumptions~\ref{ass:local} and~\ref{ass:side} of
Section~\ref{sec:setting} require; routing, scheduling and Pauli-frame processing can violate them, so they are
conditions on the architecture. We allow memory across the $N$ uses within a run, but slow
drift between runs is outside our model.

This model does not describe today's physical qubits. On many superconducting processors, $Z$ rotations, $T$ among
them, are virtual: they shift the phase of later control pulses~\cite{McKay2017}, while Clifford gates
such as $X$ and CNOT need physical pulses. The hierarchy assumed here is then reversed, so our results are
theoretical; the natural application of this access model is to logical qubits with injected $T$ gates.

Dihedral~\cite{dihedral} and interleaved~\cite{HarperFlammia2017} randomized benchmarking estimate the average fidelity
of a single $T$ gate from fitted sequence decays under Markovian, time-independent noise; we borrow the dihedral group
for our twirl. Extensions of benchmarking address non-Markovian noise~\cite{FigueroaRomero2022}, and shadow
estimation~\cite{Helsen2023} learns properties of Markovian gate sets from random sequences and final measurements. We
instead estimate $F(R)$ of a fixed network with memory directly, without fitting a decay model. Similar twirls are
used in randomized compiling~\cite{WallmanEmerson} and turn noise carried by a quantum memory into classically
correlated errors~\cite{Winick,LiuXiaoCai}. Direct fidelity estimation~\cite{FlammiaLiu,daSilva} samples a constant
number of Pauli observables, but for $\TN$ the single-shot version of its relevance-sampling estimator has second
moment $(3/2)^N$, as the Choi state of $T$ has six nonzero Pauli coefficients in dimension $4$, against $\frac32$ for ours
(Section~\ref{sec:optimality}). Clifford operations on copies of a logical magic state estimate its small infidelity to
relative precision~\cite{Lee2026}; this task does not conflict with our worst-case lower bound, which concerns additive
error for networks. Accreditation~\cite{Ferracin2019,Mills} bounds the error of a computation with trap circuits, whose ideal outcome is
certain; as we show, such checks alone cannot estimate the fidelity of $T$ gates.

These methods leave a gap: none estimates the fidelity of many uses of a non-Clifford gate with memory, using only
stabilizer operations, with a number of runs independent of the number of uses. Conceptually, since without
the gates under test the tester could be simulated classically~\cite{AaronsonGottesman2004}, we ask what such a
tester can learn about the resource that makes quantum computation universal, and what it must do: how many runs are
necessary, and which runs it cannot do without.

In our estimator, randomized routing, each use of the gate is twirled and sent through one of three qubits, chosen at
random in every run. The twirl reduces the noise of each use to no error, a phase flip, or a bit
flip with dephasing. The $X$ line starts in $\ket+$ and detects phase flips, the $Z$ line starts in $\ket0$ and detects
bit flips, and the third line stays idle. No single line singles out the error-free case, but choosing the lines with
probabilities $\frac12$, $\frac14$ and $\frac14$ does: on average, a use without error contributes a factor $1$ and a
use with any error a factor $0$, so a run has mean output $F(R)$, the probability that no use has an error. The phases of all $T$ gates on the $X$ line add up and are undone by $S^\dagger$ gates at the end, so the
output stays bounded by $\sqrt2$ for every $N$.

This leads to three main results. First, randomized routing estimates $F(R)$ to precision $\eps$ with failure
probability $\lambda$ from $\lceil 4\ln(2/\lambda)/\eps^2\rceil$ runs, for every network and independently of $N$; the
same number of distinct circuits suffices if each is executed many times. Second, in the worst case over networks this
is optimal up to a constant factor: every procedure needs of order $\ln(1/\lambda)/\eps^2$ runs, even with arbitrary
quantum operations, adaptivity and quantum memory between runs. Third, a tester with rational probabilities for its
random choices cannot avoid runs whose outcome is random even for perfect gates, since replacing every $T$ by $ZT$ acts
as a field automorphism that fixes rational outcome probabilities; deterministic checks thus cannot tell $\TN$ from
$(ZT)^{\otimes N}$, whose fidelity is $0$. We also extend the analysis to Pauli noise in the tester.

This work is organized as follows.
Section~\ref{sec:prelim} contains the mathematical preliminaries.
Section~\ref{sec:setting} introduces the tester, the network, the fidelity and the twirl. Section~\ref{sec:trr} is
devoted to estimation. After stating the estimation task in Section~\ref{sec:goal}, we present randomized routing in
Section~\ref{sec:protocol} (Algorithm~\ref{alg-RR}). Theorem~\ref{thm:trr} states that it is unbiased and needs a
number of runs independent of $N$, and Corollary~\ref{cor:shots} states that the same number of circuits suffices when
each circuit is executed many times. Section~\ref{sec:galois} derives the Galois law (Proposition~\ref{prop:galois})
and explains why runs that are random even for perfect gates cannot be avoided. Section~\ref{sec:optimality} states
the matching lower bound (Theorem~\ref{thm:estlower}) and compares it with randomized routing
(Corollary~\ref{cor:optimal}). Section~\ref{sec:pauli} replaces the perfect tester by one with Pauli noise
(Proposition~\ref{prop:pauli}). Section~\ref{sec:discussion} discusses limitations and open questions. The proofs of
Proposition~\ref{prop:galois} and Corollary~\ref{cor:optimal} are in the main text; all other proofs are in the appendices.

\section{Preliminaries}\label{sec:prelim}

Throughout, $\Id$ denotes the identity operator, $X$ and $Z$ the Pauli bit-flip and phase-flip matrices respectively, and
$\ket\pm=(\ket0\pm\ket1)/\sqrt2$ the eigenvectors of $X$. By stabilizer operations, we mean preparations of stabilizer
states, Clifford gates and measurements of Pauli observables, whose outcomes are the eigenvalues $\pm1$. The Clifford group is the normalizer of the Pauli group~\cite{Gottesman1997} and is generated, up to global phases, by the
gates $H=(X+Z)/\sqrt2$, $S=\diag(1,i)$ and $\mathrm{CNOT}$. Stabilizer states then are the
states obtained from $\ket{0\cdots0}$ by these gates. The gate under
test is $T=\diag(1,\omega)$ with $\omega=\ee{\pi/4}$.

Every circuit of the gates $H$, $S$, $\mathrm{CNOT}$ and $T$ has matrix entries in the ring
$\Z[1/\sqrt2,i]$~\cite{KMM,GilesSelinger2013}, which is contained in the number field $\Q(\omega)=\Q(i,\sqrt2)$. Every element of
$\Q(\omega)$ can be written in a unique way as $u+v\sqrt2$ with $u,v\in\Q(i)$. By $\sigma$ we denote the automorphism
of $\Q(\omega)$ with $\sigma(\omega)=-\omega$~\cite{MilneFT}. Since $i=\omega^2$ and
$\sqrt2=\omega+\omega^{-1}$, it acts as
\begin{equation}
    \sigma\bigl(u+v\sqrt2\bigr)=u-v\sqrt2,\qquad u,v\in\Q(i).
\end{equation}
Applied to matrices entry by entry, $\sigma$ respects products and tensor products. It
fixes $S$ and $\mathrm{CNOT}$, while
\begin{equation}\label{eq:sigmagates}
    \sigma(H)=-H,\qquad \sigma(T)=\diag(1,-\omega)=ZT.
\end{equation}

Let $U$ be a unitary operator. The mapping $\rho\mapsto U\rho U^\dagger$ is a unitary channel, which we also denote by $U$. By $\Delta$ we denote the
complete dephasing in the computational basis acting as $\Delta(\rho)=\sum_j\ketbra{j}{j}\rho\ketbra{j}{j}$. For a linear map
$G$, we define the corresponding operator $J_G$ given by
\begin{equation}
    J_G=\sum_{j,j'}G\bigl(\ketbra{j}{j'}\bigr)\otimes\ketbra{j}{j'},
\end{equation}
called its Choi operator.

A sequence of channels that act in a fixed causal order and may share a memory is a quantum network~\cite{CDP}. For a network
$R$ of $N$ channels acting on one qubit each, feeding one qubit of an independent pair $\sum_j\ket{j}\ket{j}$ into each
channel in causal order and discarding the final memory defines its Choi operator $J_R$, which satisfies the normalization
conditions of a quantum network~\cite{Bisio2011}.
Operations applied before, between and after the channels of a network $R$, with the measurements among them,
produce an outcome $o$, for example the string of $\pm1$ values of the measurements. By $P_R(o)$ we denote the
probability of $o$, and by $P_R(A)$ the probability of an event $A$ (a set of outcomes). It is given by the generalized Born rule~\cite{CDP}
\begin{equation}\label{eq:born}
    P_R(A)=\Tr\bigl[J_R\,\Theta_A^\top\bigr],
\end{equation}
where $\Theta_A$ is a positive operator determined by the operations and by $A$, and ${}^\top$ denotes transposition.

\section{Setting}\label{sec:setting}
In this section we first specify the experimental model and noise assumptions, then define the network fidelity $F(R)$, and finally introduce the twirl that turns general slot noise into a stochastic mixture of products of single-qubit channels.

\subsection{Network and tester}\label{sec:resources}

A single run uses the noisy $T$ gate $N$ times in a fixed order. We call these uses slots, each acting on one qubit.
The noisy gate may carry an arbitrary finite-dimensional quantum memory from one slot to
the next, so the $N$ uses together form a causally ordered quantum network $R$~\cite{Bisio2011} with Choi operator
$J_R$. The ideal network $\TN$ consists of $N$ perfect, memoryless $T$ gates, and $\ZTN$ denotes the memoryless
network in which every gate is $ZT$.

The tester prepares a stabilizer state of all its qubits at the start of the run, applies Clifford gates before,
between and after the slots, and measures every qubit in the computational basis at the end. Since the final Clifford
gate is arbitrary, this covers the measurement of any set of commuting Pauli observables. The tester may use classical
randomness and ancillas. In each slot one qubit passes through the noisy gate while the other qubits idle. The
assignment of a qubit to each slot is the routing. Mid-circuit measurements are excluded, so the tester cannot adapt
its operations between slots.

An experiment is a protocol for one such run. Its outcome $o$ is what the tester records, an event $A$ is a set of
outcomes, and the event probabilities $P_R(A)$ follow Eq.~\eqref{eq:born}, with $\Theta_A$
determined by the tester's operations.
We make four assumptions about the tester and the network.
\assm{1}{ass:perfect} The tester's operations are exact.
\assm{2}{ass:local} Noise acts only on the qubit inside a slot, with no crosstalk onto idle qubits.
\assm{3}{ass:fresh} Every run uses a fresh, independent copy of the same network $R$, whose memory starts uncorrelated
with the tester's qubits.
\assm{4}{ass:side} The network is fixed across runs and receives no classical side-information from the tester. In
particular, its action cannot depend on the tester's random classical choices, such as gate selections or qubit
routing.

\subsection{Fidelity measure}
Let $J_R$ and $J_{\TN}$ be the corresponding Choi operators of the quantum networks $R$ and $\TN$.
The quality of $R$ is measured with respect to the ideal network $\TN$ by using the fidelity measure given by
\begin{equation}\label{eq:fidelity}
    F(R)=\frac{1}{4^{N}}\Tr(J_{\TN}\,J_R).
\end{equation}
It satisfies $0 \le F(R) \le 1$, with $F(R) = 1$ if and only if $R = \TN$. Moreover, if $R = p\TN + (1-p)R'$ is a convex combination of the ideal network $\TN$, taken with probability $p$, and some network $R'$, then $F(R) \ge p$. Conversely, the fidelity $F(R)$ can be used to bound the deviation of the probability of any event $A$ from its value under $\TN$. To this end, in Section~\ref{sec:twirl} we introduce twirled networks as a tool for converting coherent errors into stochastic ones.

\subsection{Twirled network}\label{sec:twirl}

The tester places a random pair of Clifford gates around every slot. We call this procedure a twirl.
For bits
$b=(b_1,b_2,b_3)\in\{0,1\}^3$ the pair is
\begin{equation}\label{eq:twirlpair}
    U_b=Z^{b_3}S^{b_2}(XS)^{b_1}\ \text{(before the slot)},\qquad V_b=X^{b_1}(ZS)^{b_2}Z^{b_3}\ \text{(after it)}.
\end{equation}
The eight gates $U_b$ are, up to phases, the elements of the
dihedral group generated by $X$ and $S$~\cite[Eq.~(2)]{dihedral}. The gate $V_b$ is matched to $U_b$ so that an ideal
$T$ gate is unchanged up to a phase:
\begin{equation}\label{eq:twirlfix}
    V_bTU_b=\omega^{b_1}T .
\end{equation}
Random gates around noisy gates are used in the same way in randomized compiling~\cite{WallmanEmerson} and in twirls for
non-Markovian noise~\cite{Winick,LiuXiaoCai}.
In a run the bits $b$ are drawn uniformly and independently for every slot, and the twirl bits are independent of
all other choices of the run: neither the rest of the circuit nor the processing of the outcomes depends on them.
The twirled network $\overline R$ is the network $R$ between its twirl gates, averaged over the twirl bits of all
slots. Lemma~\ref{lem:twirl} expresses $\overline R$ in terms of three single-qubit maps,
\begin{equation}
    G_0=T\ \text{(no error)},\qquad G_1=ZT\ \text{(a phase flip)},\qquad G_2=X\circ\Delta\ \text{(a dephasing bit flip)},
\end{equation}
and since $\Delta\circ T=\Delta$, $G_2$ is the gate $T$ followed by complete dephasing and a bit flip.

\begin{lemma}[Twirled network]\label{lem:twirl}
    Let $\overline R$ be the network $R$ with every slot twirled independently. Then
    \begin{equation}\label{eq:mixture}
        \overline R=\sum_{y\in\{0,1,2\}^N}q_y\;G_{y_1}\otimes\cdots\otimes G_{y_N},
    \end{equation}
    where $q$ is a probability distribution, and $q_{0\cdots0}=F(R)$.
\end{lemma}

We call $y=(y_1,\dots,y_N)$ an error pattern: slot $l$ has no error if
$y_l=0$, a phase flip if $y_l=1$ and a dephasing bit flip if $y_l=2$. In a run, a twirled network thus behaves as if an error pattern $y$ were drawn from the probability distribution $q$ and the channels $G_{y_1},\dots,G_{y_N}$ were applied.

\begin{corollary}[Twirled experiments]\label{cor:rc}
    Assume the setting of Section~\ref{sec:resources} and let $F(R)\ge1-\gamma$. For every experiment of the tester with
    twirled slots and every event $A$,
    \begin{equation}
        \abs{P_{\Rbar}(A)-P_{\TN}(A)}\le\gamma ,
    \end{equation}
    where $P_{\Rbar}(A)$ is the probability of $A$ with the twirled network $\Rbar$ in the slots (Lemma~\ref{lem:twirl}),
    and $P_{\TN}(A)$ is the probability of $A$ with ideal gates.
\end{corollary}

Without the twirl the bound fails: an over-rotation of one gate about the
$Z$ axis by a small angle $\theta$ has $1-F=\sin^2(\theta/2)$ but shifts outcome probabilities by order $\theta$. The proofs of Lemma~\ref{lem:twirl} and Corollary~\ref{cor:rc} are in Appendix~\ref{app:twirl}.

\section{Estimation}\label{sec:trr}
In this section we define the estimation task and introduce randomized routing, showing that it estimates $F(R)$ in a number of runs independent of $N$, and that the same circuit count suffices when each circuit is run for multiple shots. We then use the Galois law to explain why runs that are random even for perfect gates are unavoidable, and establish a matching lower bound showing that randomized routing is optimal up to a constant factor.

\subsection{Estimation task}\label{sec:goal}
Given a precision $\eps>0$ and a failure probability $\lambda\in(0,1)$, the estimation task is to output an estimate
$\hat{F}$ satisfying $\abs*{\hat{F} - F(R)} < \eps$ with probability at least $1 - \lambda$, for every network $R$. A procedure with $k$ runs uses the network $R^{\otimes k}$ of $k$ independent copies of $R$, with Choi operator $J_R^{\otimes k}$, and $P_{R^{\otimes k}}(A)$ is the probability of an event $A$ of its $k$ runs given by Eq.~\eqref{eq:born}.

\subsection{Randomized routing}\label{sec:protocol}
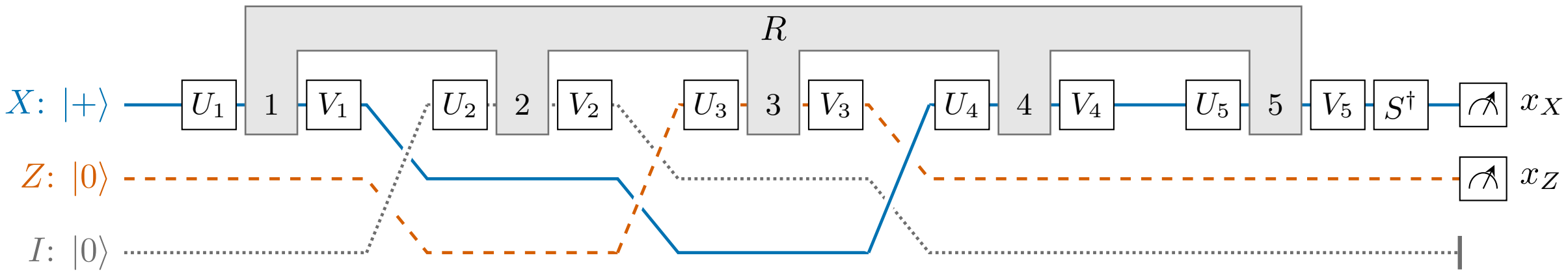
\begin{figure}[H]
    \centering
    \begin{tikzpicture}[x=0.88cm,y=1cm,font=\small,
            lx/.style={lineX,line width=0.9pt},
            lz/.style={lineZ,line width=0.9pt,dashed},
            li/.style={lineI,line width=0.9pt,densely dotted},
            over/.style={preaction={draw,white,line width=3.5pt,solid}},
            gate/.style={draw,fill=white,minimum width=5.5mm,minimum height=5mm,inner sep=1pt,font=\footnotesize},
            meter/.pic={\draw[fill=white] (-0.27,-0.22) rectangle (0.27,0.22);
                    \draw (-0.16,-0.1) arc (180:0:0.16); \draw[-stealth] (0,-0.1) -- (0.13,0.14);}]
        \draw[lx] (0.3,1.5) -- (3.1,1.5) -- (3.8,0.75) -- (6.0,0.75) -- (6.7,0) -- (8.9,0);
        \draw[lx] (9.6,1.5) -- (15.73,1.5);
        \draw[lz] (0.3,0.75) -- (3.1,0.75) -- (3.8,0) -- (6.0,0);
        \draw[lz] (6.7,1.5) -- (8.9,1.5) -- (9.6,0.75) -- (15.73,0.75);
        \draw[li] (0.3,0) -- (3.1,0);
        \draw[li] (3.8,1.5) -- (6.0,1.5) -- (6.7,0.75) -- (8.9,0.75) -- (9.6,0) -- (15.73,0);
        \draw[lineI,line width=1.2pt] (15.73,-0.17) -- (15.73,0.17);
        \draw[li,over] (3.1,0) -- (3.8,1.5);
        \draw[lz,over] (6.0,0) -- (6.7,1.5);
        \draw[lx,over] (8.9,0) -- (9.6,1.5);
        \draw[fill=black!10,draw=black!55,line width=0.5pt] (1.7,2.5) -- (13.9,2.5) -- (13.9,1.2) -- (13.3,1.2)
        -- (13.3,2.05) -- (11.0,2.05) -- (11.0,1.2) -- (10.4,1.2) -- (10.4,2.05) -- (8.1,2.05) -- (8.1,1.2) -- (7.5,1.2)
        -- (7.5,2.05) -- (5.2,2.05) -- (5.2,1.2) -- (4.6,1.2) -- (4.6,2.05) -- (2.3,2.05) -- (2.3,1.2) -- (1.7,1.2) -- cycle;
        \node at (7.8,2.28) {$R$};
        \foreach \s/\l in {2.0/1,4.9/2,7.8/3,10.7/4,13.6/5} {
                \node[font=\footnotesize] at (\s,1.5) {$\l$};
                \node[gate] at (\s-0.72,1.5) {$U_{\l}$};
                \node[gate] at (\s+0.72,1.5) {$V_{\l}$};}
        \node[gate] at (15.05,1.5) {$S^\dagger$};
        \pic at (16.0,1.5) {meter};
        \pic at (16.0,0.75) {meter};
        \node[right] at (16.27,1.5) {$x_X$};
        \node[right] at (16.27,0.75) {$x_Z$};
        \node[left,lineX] at (0.3,1.5) {$X$: $\ket+$};
        \node[left,lineZ] at (0.3,0.75) {$Z$: $\ket0$};
        \node[left,lineI] at (0.3,0) {$I$: $\ket0$};
    \end{tikzpicture}
    \caption{One run of randomized routing for $N=5$ with the assignment $t=(X,I,Z,X,X)$. The comb on top is the noisy
        network $R$: its slots $1,\dots,5$ act in this order on the top wire, and its memory may connect them. SWAP gates,
        drawn as wire crossings, route the three lines so that line $t_l$ enters slot $l$; slot $l$ is twirled by
        $U_l=U_{b^{(l)}}$ and $V_l=V_{b^{(l)}}$, where $b^{(l)}$ are its fresh twirl bits. The line $I$ is not measured. Here $m=3$, so $S^\dagger$
        acts once, and $Y=\sqrt2\,x_Xx_Z$.}\label{fig:rr}
\end{figure}

Randomized routing uses three qubits, the $X$ line, the $Z$ line and the idle line $I$. In every run it draws an
assignment $t=(t_1,\dots,t_N)\in\{X,Z,I\}^N$ with independent entries, each equal to $X$, $Z$ or $I$ with
probabilities $\frac12$, $\frac14$, $\frac14$, and line $t_l$ passes through slot $l$.
The procedure is given in Algorithm~\ref{alg-RR} and illustrated in Figure~\ref{fig:rr}.

\begin{algorithm}[tbp]
    \caption{Randomized routing: estimate the fidelity $F(R)$}
    \label{alg-RR}
    \begin{algorithmic}[1]
        \Require $N \in \mathbb{N}$, $\varepsilon>0$, $\lambda \in (0,1)$
        \Ensure $\hat F \in \R$ such that $P_{R^{\otimes k}}\bigl(\abs*{\hat F-F(R)} < \varepsilon\bigr) \ge 1 - \lambda$
        \State $k\gets\lceil 4\ln(2/\lambda)/\varepsilon^2\rceil$, the number of runs; every run uses three qubits: the $X$ line, the $Z$ line and the idle line $I$.
        \For{$r=1,\ldots,k$}
        \State Draw the assignment $t$: each $t_l$ independently $X$, $Z$ or $I$, with probabilities $\frac12$, $\frac14$, $\frac14$; let $m$ be the number of slots $l$ with $t_l=X$.
        \State Prepare the $X$ line in $\ket+$ and the other lines in $\ket0$; pass the assigned line through each slot $1,\dots,N$ in order, every slot twirled with fresh bits (Section~\ref{sec:twirl}).
        \State Apply $(S^\dagger)^{\lfloor m/2\rfloor}$ to the $X$ line; measure observable $X$ on the $X$ line (outcome $x_X = \pm 1$) and observable $Z$ on the $Z$ line (outcome $x_Z = \pm 1$).
        \State $Y_r\gets\sqrt2^{\,[m\text{ odd}]}\,x_X\,x_Z$, where $[\,\cdot\,]$ is $1$ if the bracketed statement is true and $0$ otherwise.
        \EndFor
        \State \Return $\hat F=\frac1k\sum_{r=1}^k Y_r$.
    \end{algorithmic}
\end{algorithm}

The following theorem shows that Algorithm~\ref{alg-RR} is unbiased and solves the estimation task with a number of runs independent of $N$.

\begin{theorem}[Randomized routing]\label{thm:trr}
    Assume the setting of Section~\ref{sec:resources}. For every $N\ge1$ and every network $R$, the output of a run
    satisfies $\E[Y]=F(R)$. Consequently, by Hoeffding's inequality~\cite{Vershynin}, the mean $\hat F$
    of $k\ge4\ln(2/\lambda)/\eps^2$ runs satisfies $\abs*{\hat F-F(R)}<\eps$ with probability at least $1-\lambda$.
\end{theorem}

The expectation is over the assignment, the twirl bits and the outcomes of the run; the $k$ runs draw their assignments and their twirl bits independently (Algorithm~\ref{alg-RR}). Only the number of runs is independent of $N$: each run uses all $N$ slots and $O(N)$ Clifford gates, so $k$ runs use the gate $Nk=O(N\eps^{-2}\ln(2/\lambda))$ times.

To see why $\E[Y]=F(R)$, note that by Lemma~\ref{lem:twirl} a run acts as a run on a product network $G_{y_1}\otimes\cdots\otimes G_{y_N}$ with $y$ drawn from $q$.
The three lines never interact, so for fixed $t$ and $y$ the mean of $Y$ factors into one reading $\phi_{t_l}(y_l)$ per slot (Table~\ref{tab:readings}; Lemma~\ref{trr:lem:fixed}).
On the $Z$ line (input $\ket0$), $T$ and $ZT$ leave $\ket0$ unchanged (reading $+1$), while $G_2$ flips $\ket0$ to $\ket1$ (reading $-1$).
On the $X$ line (input $\ket+$), the $(S^\dagger)^{\lfloor m/2\rfloor}$ gates and the $\sqrt2^{\,[m\text{ odd}]}$ factor give mean $+1$ when all slots apply $T$; each phase flip $ZT$ reverses the sign of $X$ (reading $-1$), and $G_2$ dephases the qubit to $\Id/2$ (reading $0$).
No single line isolates $G_0$ with readings $1,0,0$; for instance, a fixed assignment on the $X$ line misses pairs of phase flips, since $(-1)^2=1$. However, averaging each slot over $X,Z,I$ with weights $\frac12,\frac14,\frac14$ gives $1,0,0$.
Because the $t_l$ are independent, averaging over $t$ yields $\E[Y\mid y]=\prod_l[y_l=0]$, and hence $\E[Y]=q_{0\cdots0}=F(R)$ (Appendix~\ref{app:trr}).

\begin{table}[H]
    \centering
    \renewcommand{\arraystretch}{1.3}
    \begin{tabular}{lccccc}
        \hline
        line                                                            & weight    & reading  & $G_0=T$ & $G_1=ZT$ & $G_2=X\circ\Delta$ \\
        \hline
        $X$, input $\ket+$                                              & $\frac12$ & $\phi_X$ & $1$     & $-1$     & $0$                \\
        $Z$, input $\ket0$                                              & $\frac14$ & $\phi_Z$ & $1$     & $1$      & $-1$               \\
        $I$, input $\ket0$                                              & $\frac14$ & $\phi_I$ & $1$     & $1$      & $1$                \\
        \hline
        \multicolumn{3}{l}{$\frac12\phi_X+\frac14\phi_Z+\frac14\phi_I$} & $1$       & $0$      & $0$                                     \\
        \hline
    \end{tabular}
    \caption{Readings of one slot in randomized routing, for each line and each channel $G_0$ (no error), $G_1$ (phase flip),
        $G_2$ (dephasing bit flip) of the twirled slot; the weight is the probability that the slot is assigned to the
        line.}\label{tab:readings}
\end{table}

In practice, one often executes each sampled circuit for several shots rather than drawing a new circuit on every run. The following corollary shows that this leaves the estimator unbiased and preserves the bound on the number of circuits.
\begin{corollary}[Circuits and shots]\label{cor:shots}
    Assume the setting of Section~\ref{sec:resources}.
    For every $N\ge1$ and every network $R$, draw $M$ circuits independently from the distribution of one run of Algorithm~\ref{alg-RR}, where a circuit consists of an assignment $t$ and twirl bits for all slots.
    Execute each circuit $s\ge1$ times; each shot runs on a fresh copy of the network~\ref{ass:fresh} with that circuit's assignment and twirl bits.
    Then the mean $\hat F$ of all $Ms$ outputs $Y$ satisfies $\E[\hat F]=F(R)$.
    Consequently, by Hoeffding's inequality~\cite{Vershynin} for the $M$ circuit means, $M\ge4\ln(2/\lambda)/\eps^2$ circuits give $\abs*{\hat F-F(R)}<\eps$ with probability at least $1-\lambda$, for every $s\ge1$.
\end{corollary}

The proof is in Appendix~\ref{app:trr}. The bound counts circuits: repeating a circuit averages over the measurement
outcomes, but not over the assignment and the twirl bits. For $s=1$ the corollary is Theorem~\ref{thm:trr}.

\subsection{Reason for the design: the Galois law}\label{sec:galois}

In randomized routing the runs with odd $m$ have irrational ideal outcome probabilities: $x_X$ has the ideal mean
$1/\sqrt2$, which the factor $\sqrt2$ in $Y$ compensates (see Section~\ref{sec:protocol}). If the random choices of the tester have rational probabilities, no estimator of the fidelity built from runs of the tester can avoid irrational ideal outcome probabilities; the reason is Proposition~\ref{prop:galois}.

\begin{proposition}[Galois law]\label{prop:galois}
    For every experiment of the tester in which classical random choices have rational probabilities, and for
    every outcome $o$,
    \begin{equation}
        P_{\ZTN}(o)=\sigma\bigl(P_{\TN}(o)\bigr).
    \end{equation}
    In particular, an outcome whose ideal probability is rational, such as $0$ or $1$, keeps its probability
    when every $T$ is replaced by $ZT$.
\end{proposition}
\begin{proof}
    Let us fix the classical choices. The ideal run is a circuit of gates $H$, $S$, $\mathrm{CNOT}$ and $T$ (and Pauli gates and
    computational-basis projections) on $\ket{0\cdots0}$, with matrix entries in $\Q(\omega)$. Since $\sigma$ respects
    sums and products, Eq.~\eqref{eq:sigmagates} shows that replacing every $T$ by $ZT=\sigma(T)$ changes the circuit operator
    $U$ into $\sigma(U)$ up to a global sign, which comes from the $H$ gates. Every amplitude $\xi$ thus
    becomes $\pm\sigma(\xi)$, and since $\sigma$ commutes with complex conjugation, $\abs{\xi}^2$ becomes
    $\sigma(\abs{\xi}^2)$. The probability of $o$ is a sum of such terms, averaged over the classical choices with
    rational weights, and $\sigma$ respects sums and fixes every rational number.  This also gives the last statement.
\end{proof}
The automorphism $\sigma$ and the preservation of zero probabilities appear in the proof of Proposition~5.8 of~\cite{Beverland},
for lower bounds on $T$ counts, and $\sigma$ pairs complementary fault patterns of magic-state distillation
in~\cite{BaladaGaggioli2026}; Proposition~\ref{prop:galois} formulates this mechanism for the tester.

\paragraph{Consequence for the design.} Assume the tester's random choices have rational
probabilities. Let $o$ be an outcome of an experiment whose ideal probability $P_{\TN}(o)$ is rational. Outcome probabilities are
linear in the Choi operator of the network (Eq.~\eqref{eq:born}), so by Proposition~\ref{prop:galois} the networks
\begin{equation}\label{eq:TZT}
    R_p=p\TN + (1-p) \ZTN,\qquad 0\le p\le1,
\end{equation}
satisfy, for every $p$,
\begin{equation}\label{eq:blind}
    P_{R_p}(o)=p\,P_{\TN}(o)+(1-p)\,P_{\ZTN}(o)=P_{\TN}(o).
\end{equation}
If every outcome of every run of a protocol has a rational ideal probability, applying Eq.~\eqref{eq:blind} to each run conditioned on earlier outcomes shows that the joint distribution of all outcomes is the same for every $R_p$, even though $F(R_p)=p$ (Appendix~\ref{app:rates}) ranges from $0$ to $1$.
Consequently, no such protocol can estimate $F$.
This rules out, in particular, protocols built solely from deterministic checks (such as the trap circuits of accreditation~\cite{Ferracin2019,Mills}), where for every choice of the tester one outcome has ideal probability $1$.
Runs with irrational ideal outcome probabilities, which are random even for perfect gates since $0$ and $1$ are rational, are therefore unavoidable.
In randomized routing these are the runs with odd $m$, where $x_X=\pm1$ occurs with ideal probabilities $(2\pm\sqrt2)/4$
and $Y$ carries the factor $\sqrt2$. The runs with even $m$ give $x_X=x_Z=+1$ with certainty for every $R_p$
(Lemma~\ref{trr:lem:fixed}\ref{trr:it:Z}--\ref{trr:it:X}).

\subsection{Optimality}\label{sec:optimality}
Algorithm~\ref{alg-RR} solves the estimation task in $\lceil 4\ln(2/\lambda)/\eps^2\rceil$ runs using only stabilizer operations and final measurements. We now show that the $\ln(1/\lambda)/\eps^2$ scaling is unavoidable, even when the procedure may use arbitrary quantum operations, ancillas and quantum memory across runs, and may measure at any time and adapt its operations to the outcomes.
\begin{theorem}[Optimality for estimation]\label{thm:estlower}
    Let $0 < \lambda < \frac14$ and $L = \ln\bigl(1/(4\lambda)\bigr)$. For $0 < \eps < \frac12$, any procedure with
    arbitrary quantum operations that solves the estimation task for all networks needs at least
    $L\big/\ln\frac{1}{1-4\eps^2}\approx L/(4\eps^2)$ runs.
\end{theorem}

The proof, given in Appendix~\ref{app:rates}, shows that a procedure for the estimation task distinguishes the networks
$R_{1/2-\eps}$ and $R_{1/2+\eps}$ of Eq.~\eqref{eq:TZT}, whose fidelities differ by $2\eps$.

Theorem~\ref{thm:trr} bounds the number of runs via $\ln(2/\lambda)/\eps^2$, whereas Theorem~\ref{thm:estlower} uses $L=\ln\bigl(1/(4\lambda)\bigr)$ and $\ln\frac{1}{1-4\eps^2}$. Writing both bounds in terms of $L/\eps^2$ for small $\eps$ and $\lambda$ shows directly that Algorithm~\ref{alg-RR} is optimal up to a constant factor.
\begin{corollary}[Constant-factor optimality]\label{cor:optimal}
    For $0<\lambda\le\frac1{16}$, $0<\eps\le\frac14$ and $L=\ln\bigl(1/(4\lambda)\bigr)$, Algorithm~\ref{alg-RR} uses at most $10L/\eps^2+1$ runs, whereas by Theorem~\ref{thm:estlower} every procedure for the estimation task needs at least $3L/(16\eps^2)$ runs, for every $N\ge1$.
\end{corollary}
\begin{proof}
    For $\lambda\le\frac1{16}$, $\ln(2/\lambda)\le\frac52L$, so $\lceil4\ln(2/\lambda)/\eps^2\rceil\le 10L/\eps^2+1$.
    For $\eps\le\frac14$, $\ln\frac{1}{1-4\eps^2}\le\frac{16}{3}\eps^2$, so the lower bound of Theorem~\ref{thm:estlower} is at least $3L/(16\eps^2)$.
\end{proof}

The constant-factor gap in Corollary~\ref{cor:optimal} comes mainly from Hoeffding's inequality and the lower-bound proof; a direct variance comparison at $R_{1/2}$ gives a factor of $5$.
In randomized routing, $Y^2=2^{[m\text{ odd}]}$ and $m$ is odd with probability $\frac12$, so $\E[Y^2]=\frac32$ and $\hat F$ has variance $\bigl(\frac32-F(R)^2\bigr)/k$.
On the family $R_p$ alone, a procedure with arbitrary operations can tell $\TN$ from $\ZTN$ with certainty in each run, since $\operatorname{Tr}(J_{\TN}J_{\ZTN})=0$.
By Lemma~\ref{ra:lem-copies}, the record of $k$ runs depends on $p$ only through $k$ coin tosses of bias $p$, whose mean estimates $F(R_p)=p$ with variance $p(1-p)/k$.
At $p=\frac12$ (around which Theorem~\ref{thm:estlower} is proved), the two variances are $\frac54/k$ and $\frac14/k$, so randomized routing with $5k$ runs matches the variance of $k$ coin tosses.

Randomized routing requires no entangled preparation of the tester's qubits. In the twirled description of
Lemma~\ref{lem:twirl}, each error pattern $y$ acts through the product network $\Gy$, which never couples the three
lines (Lemma~\ref{trr:lem:fixed}), and averaging over $y$ produces only classical correlations between them. The $X$
line accumulates the phases of all slots assigned to it before the final correction $(S^\dagger)^{\lfloor m/2\rfloor}$
and the measurement, which keeps the output bounded by $\sqrt2$, independently of $N$. For comparison, keep the random
assignments $t$ of Algorithm~\ref{alg-RR}, but give each slot with $t_l=X$ a fresh qubit in $\ket+$, measured in $X$
with outcome $x_l$, and each slot with $t_l=Z$ a fresh qubit in $\ket0$, measured in $Z$ with outcome $z_l$; the slots
with $t_l=I$ are served by the $I$ line as in Algorithm~\ref{alg-RR}. Multiplying the rescaled outcomes, whose means are the readings
$\phi_{t_l}(y_l)$ of Table~\ref{tab:readings}, gives the unbiased output
\begin{equation*}
    Y_{\mathrm{sep}}=2^{m/2}\prod_{l:\,t_l=X}x_l\prod_{l:\,t_l=Z}z_l .
\end{equation*}
Since $Y_{\mathrm{sep}}^2=2^m$ and $m\sim\mathrm{Bin}(N,\frac12)$, its second moment is $\E[Y_{\mathrm{sep}}^2]=(3/2)^N$,
whereas randomized routing has $\E[Y^2]=\frac32$. Coherent accumulation on the $X$ line therefore avoids the
exponential variance of this separate-readout product estimator. For the worst-case additive-error estimation task,
entanglement and arbitrary quantum operations can improve the number of runs by at most a constant factor
(Theorem~\ref{thm:estlower}).

\subsection{Pauli noise in the tester}\label{sec:pauli}
A Pauli channel applies a Pauli operator (a tensor product of $\Id$, $X$, $Z$ and $XZ$) drawn at random. In place
of~\ref{ass:perfect}, we consider \assm{1$'$}{ass:pauli}: every preparation and every Clifford gate of the tester is
followed, and every measurement preceded, by a Pauli channel on the tester's qubits, to which~\ref{ass:local} does not
apply. The channel may depend on the operation and on the assignment $t$, but not on the twirl bits: each $U_b$ and
each $V_b$, the identity included, is applied as one gate, and the channel after it is the same for all eight $b$.
The channel after $U_b$ commutes with the gate $S$ on the qubit in the slot, that is, Pauli operators that differ by
an exchange of $X$ and $XZ$ on this qubit are equally likely (as for depolarizing noise and phase flips, but not for
bit flips alone). The Pauli operators are drawn independently of the network $R$ and its memory.

Let $w(t)$ be the probability of the assignment $t$, $\kappa(t)$ the mean $\E[Y\mid t]$ under~\ref{ass:pauli} for
$R=\TN$, $\bar\kappa=\sum_tw(t)\kappa(t)$ and $\zeta=\sum_tw(t)\abs{\kappa(t)-\bar\kappa}$, and $\E^{\mathrm{ex}}$
the expectation under~\ref{ass:perfect}.

\begin{proposition}[Pauli noise in the tester]\label{prop:pauli}
    Assume the setting of Section~\ref{sec:resources} with~\ref{ass:perfect} replaced by~\ref{ass:pauli}. For every
    $N\ge1$, every network $R$ and every assignment $t$, the output of a run satisfies
    \begin{equation}\label{eq:pauli}
        \E[Y\mid t]=\kappa(t)\,\E^{\mathrm{ex}}[Y\mid t].
    \end{equation}
    Consequently, $\abs{\E[Y]-\bar\kappa\,F(R)}\le\zeta\,\bigl(1-F(R)\bigr)$, and $\E[Y/\kappa(t)]=F(R)$ if
    $\kappa(t)\ne0$ for every $t$. Moreover, $\abs{\kappa(t)}\le1$ for every $t$, and $\zeta\le1-\bar\kappa^2$.
\end{proposition}

The proof is in Appendix~\ref{app:pauli}. By~\ref{ass:pauli} the channel after a gate $U_b$ commutes with $U_b$ and can be placed before it.
The twirl pairs are then exact, and a run acts as a run on a product network with error pattern $y$ drawn from $q$ (Lemma~\ref{lem:twirl}).
For fixed Pauli operators the lines stay uncoupled and the mean of $Y$ given $t$ and $y$ changes by a factor independent of $y$, so on average it is $\kappa(t)\prod_l\phi_{t_l}(y_l)$.
The bound follows since $\sum_tw(t)\prod_l\phi_{t_l}(y_l)=0$ for $y\ne0\cdots0$ and $\abs{\phi_{t_l}(y_l)}\le1$.

Proposition~\ref{prop:pauli} concerns bias, not sampling cost. For known $\kappa(t)$ with $\kappa_{\min}=\min_t\abs{\kappa(t)}>0$, $\abs{Y/\kappa(t)}\le\sqrt2/\kappa_{\min}$, so by Hoeffding's inequality $k\ge4\ln(2/\lambda)/(\eps^2\kappa_{\min}^2)$ runs suffice, and $\kappa_{\min}$ can decay with $N$: independent phase flips with probability $0<\eta<\frac12$ on every qubit of the tester after every $V_b$ give $\kappa(t)=(1-2\eta)^N$ for every $t$, so $\zeta=0$ but $\mathrm{Var}[Y/\kappa(t)]=\frac32(1-2\eta)^{-2N}-F(R)^2$.
The $N$-independent number of runs of Theorem~\ref{thm:trr} thus relies on~\ref{ass:perfect}.

A control experiment, Algorithm~\ref{alg-RR} with ideal $T$ gates in the slots and the same tester noise, measures $\bar\kappa$ as the mean of $Y$, but needs this trusted reference beyond $R$; otherwise $\bar\kappa$ must come from a model of the tester's noise or a separate calibration.
If $\bar\kappa>0$, then $\abs{\E[Y]/\bar\kappa-F(R)}\le(\zeta/\bar\kappa)\bigl(1-F(R)\bigr)\le(1/\bar\kappa-\bar\kappa)\bigl(1-F(R)\bigr)$, so $1-\E[Y]/\bar\kappa$ equals $1-F(R)$ up to a relative error of at most $1/\bar\kappa-\bar\kappa$ (about $0.02$ for $\bar\kappa=0.99$).
Estimated factors, $\bar\kappa$ or $\kappa(t)$, add their statistical error and possibly a ratio bias.
The individual $\kappa(t)$ and $\zeta$ are not determined by $\bar\kappa$; they require a noise model or control runs for individual assignments, of which there are $3^N$.

\section{Conclusion and discussion}\label{sec:discussion}

We have shown that the fidelity $F(R)$ of $N$ uses of a noisy $T$ gate, which may carry arbitrary quantum memory from
one use to the next, can be estimated with stabilizer states, Clifford gates and final computational-basis measurements
alone. Randomized routing uses three qubits and $\lceil 4\ln(2/\lambda)/\eps^2\rceil$ runs for every $N$, its estimator
is unbiased, and no decay curve has to be fitted. By Theorem~\ref{thm:estlower}, no procedure improves this scaling by
more than a constant factor, even with arbitrary quantum operations, adaptive measurements and quantum memory across
runs. Together with Corollary~\ref{cor:rc}, the estimate bounds how far every event probability of a twirled experiment
can deviate from its ideal value.

This complements dihedral benchmarking~\cite{dihedral}, which fits average gate fidelities under Markovian noise, and
direct fidelity estimation~\cite{FlammiaLiu,daSilva}, whose single-shot estimator has second moment $(3/2)^N$ for
$\TN$. The Galois law (Proposition~\ref{prop:galois}) explains why runs that are random even for ideal gates cannot be
avoided: protocols built solely from deterministic checks, such as the trap circuits of
accreditation~\cite{Ferracin2019,Mills}, cannot detect the replacement of $T$ by its Galois conjugate $ZT$.

The guarantee concerns absolute precision. For memoryless noise, $F(R)$ is the product of the process fidelities of the
$N$ uses and decreases with $N$, so resolving a small $F(R)$ to relative precision requires $\eps$ of order $F(R)$; for
applications, however, the relevant regime is $F(R)$ close to $1$. Our results rely on
\ref{ass:local}--\ref{ass:side}, which exclude crosstalk, correlations between runs such as slow drift, and noise that
depends on the tester's random choices.
Pauli noise in the tester obeying~\ref{ass:pauli} rescales the mean of $Y$ for each assignment $t$ by a factor
$\kappa(t)$; given $\bar\kappa$, from a noise model or a control experiment with trusted ideal $T$ gates, $1-F(R)$
follows up to the relative error $\zeta/\bar\kappa\le1/\bar\kappa-\bar\kappa$ and the error of the estimated
$\bar\kappa$, but the correction can increase the number of runs exponentially in $N$ (Section~\ref{sec:pauli}).
Two questions remain open: whether the factor of $5$ in variance found at $R_{1/2}$ (Section~\ref{sec:optimality}) is
intrinsic to stabilizer testers without mid-circuit measurements, and how the approach extends to multi-qubit
non-Clifford gates. For $\mathrm{CCZ}$, whose matrix entries are rational, $\sigma$ fixes the gate, so the obstruction of
Proposition~\ref{prop:galois} does not arise in the same form.

\section*{Acknowledgment}
A. B\'ilek and P. Lewandowska are  supported by the Ministry of Education, Youth and Sports of the Czech Republic through the e-INFRA CZ (ID:90254).  R. Kukulski is supported by the European Union under the Quantum error correction codes enhanced by reinforcement learning dedicated for the Ising model-based optimization, contract nr. 01906/2025/RRC via the Operational Programme Just Transition and Moravian-Silesian Region.
    {\L}. Pawela is supported by the National Science Center (NCN), Poland, under Project Sonata Bis No. 2025/58/E/ST6/00422. Z. Pucha{\l}a is supported by the National Science Center (NCN), Poland, under Project Opus No. 2022/47/B/ST6/02380.
M. Lampart is supported by the Ministry of Education, Youth and Sports of the Czech Republic through the e-INFRA CZ (ID:90254), with the financial support of the European Union under the REFRESH -- Research Excellence For REgion Sustainability and High-tech Industries project number CZ.10.03.01/00/22\_003/0000048 via the Operational Programme Just Transition.

\bibliographystyle{ieeetr}
\bibliography{refs}

\newpage
\appendix

\section{The twirl}\label{app:twirl}
This appendix presents the proofs of Lemma~\ref{lem:twirl}
and Corollary~\ref{cor:rc}.

For an operator $B$ let $\ketV{B}=(B\otimes\Id)\sum_j\ket j\ket j$ be its vectorization, so that the Choi operator of
$\rho\mapsto B\rho B^\dagger$ is $\projV{B}$. The identity $(U\otimes\Id)\ketV{\Id}=(\Id\otimes U^\top)\ketV{\Id}$ gives
$(V\otimes U^\top)\ketV{B}=\ketV{VBU}$; by linearity (since any linear map $G$ is a sum of terms $B(\,\cdot\,)B'^\dagger$,
whose Choi operators are $\ketbraV{B}{B'}$), it follows that for any linear map $G$ on one qubit and unitaries $U$ and $V$,
\begin{equation}\label{eq:conj}
    J_{VG(U\,\cdot\,U^\dagger)V^\dagger}=(V\otimes U^\top)\,J_G\,(V\otimes U^\top)^\dagger ;
\end{equation}
the transpose on $U$ comes from the convention for Choi operators. The twirl pair with bits $b$
(Eq.~\eqref{eq:twirlpair}) thus conjugates the Choi operator of a single-qubit map by $W_b=V_b\otimes U_b^\top$. For a
general treatment of such twirls on Choi operators see~\cite{MarkiewiczPawelaPuchala2026}.

\begin{proof}[Proof of Lemma~\ref{lem:twirl}]
    We first compute the single-slot average $\mathcal T(J)=\frac18\sum_{b\in\{0,1\}^3}W_bJW_b^\dagger$ on $\C^2\otimes\C^2$
    in terms of the operators
    \begin{equation}\label{eq:Pi}
        \Pi_0=\tfrac12J_T,\qquad\Pi_1=\tfrac12J_{ZT},\qquad\Pi_2=J_{X\circ\Delta}=\ketbra{01}{01}+\ketbra{10}{10},
    \end{equation}
    where the last equality holds because $X\circ\Delta(\ketbra{j}{j'})=\delta_{jj'}\ketbra{j\oplus1}{j\oplus1}$
    (with $\oplus$ addition modulo~$2$). Writing $E_1:=\vspan\{\ket{00},\ket{11}\}$, the vectors
    $\ketV{T}/\sqrt2=(\ket{00}+\omega\ket{11})/\sqrt2$ and $\ketV{ZT}/\sqrt2=(\ket{00}-\omega\ket{11})/\sqrt2$ are orthonormal
    and span $E_1$, so the operators $\Pi_0,\Pi_1,\Pi_2$ are orthogonal projectors summing to $\Id$.

    Because $Z^\top=Z$, $S^\top=S$, $(XS)^\top=SX$, and $Z\otimes Z=(ZS\otimes S)^2$, transposing $U_b$ in
    Eq.~\eqref{eq:twirlpair} gives
    \begin{equation}\label{eq:Wfactor}
        W_b=V_b\otimes U_b^\top=D_1^{b_1}D_2^{b_2+2b_3},\qquad D_1=X\otimes SX,\quad D_2=ZS\otimes S.
    \end{equation}
    In the computational basis $\{\ket{00},\ket{01},\ket{10},\ket{11}\}$, $D_2=\diag(1,i,-i,1)$ is a unitary of order $4$
    whose eigenspaces for the eigenvalues $1$, $i$ and $-i$ are $E_1$, $\C\ket{01}$ and $\C\ket{10}$. Since $b_2+2b_3$
    takes each value in $\{0,1,2,3\}$ once as $(b_2,b_3)$ varies over $\{0,1\}^2$, averaging over $(b_2,b_3)$ averages
    over the four powers of $D_2$ and therefore pinches $J$ onto these eigenspaces:
    \begin{equation*}
        \frac14\sum_{b_2,b_3\in\{0,1\}}D_2^{b_2+2b_3}J(D_2^\dagger)^{b_2+2b_3}
        =P_{E_1}JP_{E_1}+\bra{01}J\ket{01}\ketbra{01}{01}+\bra{10}J\ket{10}\ketbra{10}{10},
    \end{equation*}
    where $P_{E_1}=\Pi_0+\Pi_1$ is the projector onto $E_1$. Next, $D_1=X\otimes SX$ maps
    \begin{equation*}
        \ket{00}\mapsto i\ket{11},\qquad \ket{11}\mapsto\ket{00},\qquad \ket{01}\mapsto\ket{10},\qquad \ket{10}\mapsto i\ket{01}.
    \end{equation*}
    We evaluate the average over $b_1\in\{0,1\}$ on the two blocks separately. On $E_1$, since $\omega^2=i$, the
    orthonormal vectors $\ketV{T}/\sqrt2$ and $\ketV{ZT}/\sqrt2$ are eigenvectors of $D_1$ with eigenvalues $+\omega$ and
    $-\omega$. Conjugating by $D_1$ fixes $\Pi_0$ and $\Pi_1$ and negates their cross-terms. Averaging over $b_1$
    therefore reduces $P_{E_1}JP_{E_1}$ to $\Pi_0J\Pi_0+\Pi_1J\Pi_1=\Tr(\Pi_0J)\Pi_0+\Tr(\Pi_1J)\Pi_1$. On
    $E_1^\perp=\vspan\{\ket{01},\ket{10}\}$, conjugation by $D_1$ exchanges $\ketbra{01}{01}$ and $\ketbra{10}{10}$.
    Averaging over $b_1$ thus gives $\frac12\bigl(\bra{01}J\ket{01}+\bra{10}J\ket{10}\bigr)\Pi_2=\frac12\Tr(\Pi_2J)\Pi_2$.
    Combining the two blocks and using $\Pi_e/\Tr\Pi_e=\frac12J_{G_e}$ for $e\in\{0,1,2\}$ gives
    \begin{equation}\label{eq:Tslot}
        \mathcal T(J)=\Tr(\Pi_0J)\,\Pi_0+\Tr(\Pi_1J)\,\Pi_1+\tfrac12\Tr(\Pi_2J)\,\Pi_2
        =\frac12\sum_{e=0}^2\Tr(\Pi_eJ)\,J_{G_e}.
    \end{equation}
    Two consequences follow directly. First, $D_2\ketV{T}=\ketV{T}$ and $D_1\ketV{T}=\omega\ketV{T}$ give
    $W_b\ketV{T}=\omega^{b_1}\ketV{T}$, which by $(V_b\otimes U_b^\top)\ketV{T}=\ketV{V_bTU_b}$ yields
    Eq.~\eqref{eq:twirlfix}. Second, each of $D_1$ and $D_2$ preserves $\Pi_0,\Pi_1,\Pi_2$ under conjugation, so
    $W_bJ_{G_e}W_b^\dagger=J_{G_e}$ for every $b$ and $e\in\{0,1,2\}$.

    Now fix the twirl bits $\mathbf b=(b^{(1)},\dots,b^{(N)})$ of all $N$ slots and write $J_R$ as a linear
    combination of tensor products of single-slot operators on $\C^2\otimes\C^2$. Composing $R$ with the twirl gates
    is linear in $J_R$~\cite[Def.~2, Eq.~(14), Theorem~1]{CDP} and applies Eq.~\eqref{eq:conj} to each slot, so the
    network together with its twirl gates has Choi operator $W_{\mathbf b}J_RW_{\mathbf b}^\dagger$ with
    $W_{\mathbf b}=W_{b^{(1)}}\otimes\cdots\otimes W_{b^{(N)}}$. Averaging over the uniform, independent twirl bits
    and applying Eq.~\eqref{eq:Tslot} to every slot gives
    \begin{equation}\label{eq:avg}
        J_{\overline R}=\frac1{8^N}\sum_{\mathbf b}W_{\mathbf b}J_RW_{\mathbf b}^\dagger=\mathcal T^{\otimes N}(J_R)
        =\sum_{y\in\{0,1,2\}^N}q_y\,J_{G_{y_1}}\otimes\cdots\otimes J_{G_{y_N}},
    \end{equation}
    where $q_y=2^{-N}\Tr(\Pi_yJ_R)$ with $\Pi_y=\Pi_{y_1}\otimes\cdots\otimes\Pi_{y_N}$. Since $J_R\ge0$ and
    $\Tr J_R=2^N$~\cite[Lemma~4, Corollary~1]{CDP}, $J_R/2^N$ is a density operator, and since $\{\Pi_y\}$ is a projective
    measurement ($\sum_y\Pi_y=\Id$), the weights $q_y$ are Born probabilities ($q_y\ge0$ and $\sum_yq_y=1$). Moreover,
    $\Pi_{0\cdots0}=(\frac12J_T)^{\otimes N}=J_{\TN}/2^N$ gives $q_{0\cdots0}=4^{-N}\Tr(J_{\TN}J_R)=F(R)$. Because a
    network is determined by its Choi operator, Eq.~\eqref{eq:avg} is Eq.~\eqref{eq:mixture}.
\end{proof}

Consider an experiment of the tester with twirled slots (Section~\ref{sec:twirl}). For fixed twirl bits $\mathbf b$, write
$R_{\mathbf b}$ for the network together with its twirl gates, which has Choi operator
$W_{\mathbf b}J_RW_{\mathbf b}^\dagger$. By~\ref{ass:perfect}, \ref{ass:side} and the independence of the twirl bits from
the rest of the experiment, the remaining operations of the experiment (without the twirl
gates) define an operator $\Theta_A$ in the generalized Born rule~\eqref{eq:born} that does not depend on $\mathbf b$. Averaging over $\mathbf b$
and using Eq.~\eqref{eq:avg} therefore gives, for every event $A$,
\begin{equation}\label{eq:opread}
    \E_{\mathbf b}\bigl[P_{R_{\mathbf b}}(A)\bigr]=P_{\overline R}(A)=\sum_{y\in\{0,1,2\}^N}q_y\,P_{\Gy}(A),
\end{equation}
where $P_{\Gy}(A)$ is the probability of $A$ in the same experiment with the product network
$\Gy=G_{y_1}\otimes\cdots\otimes G_{y_N}$ in place of $R$ and without the twirl gates.

\begin{proof}[Proof of Corollary~\ref{cor:rc}]
    By Eq.~\eqref{eq:twirlfix}, $V_bTU_b=\omega^{b_1}T$, so twirling $\TN$ leaves every outcome probability unchanged
    (whether $P_{\TN}(A)$ is evaluated with or without the twirl gates). If $F(R)=1$, then $q_{0\cdots0}=1$ and
    Eq.~\eqref{eq:opread} gives $P_{\overline R}(A)=P_{\TN}(A)$. Otherwise $F(R)<1$, and setting
    $R_{\mathrm{err}}=\sum_{y\ne0\cdots0}\frac{q_y}{1-F(R)}\,\Gy$ defines a convex mixture of product
    networks, hence a quantum network satisfying $\overline R=F(R)\TN+\bigl(1-F(R)\bigr)R_{\mathrm{err}}$. By
    Eq.~\eqref{eq:opread} and linearity of the Born rule,
    \begin{equation*}
        P_{\overline R}(A)-P_{\TN}(A)=\bigl(1-F(R)\bigr)\bigl(P_{R_{\mathrm{err}}}(A)-P_{\TN}(A)\bigr),
    \end{equation*}
    and since $P_{R_{\mathrm{err}}}(A),P_{\TN}(A)\in[0,1]$, this difference has modulus at most $1-F(R)\le\gamma$.
\end{proof}

\section{Proofs of Theorem~\ref{thm:trr} and Corollary~\ref{cor:shots}}\label{app:trr}
This appendix presents the proofs of Theorem~\ref{thm:trr} and Corollary~\ref{cor:shots}.

After the twirl a single slot applies one of the channels $G_0$, $G_1$, $G_2$. Writing $e\in\{0,1,2\}$ for its index,
the readings $\phi_X(e)$, $\phi_Z(e)$, $\phi_I(e)$ of Table~\ref{tab:readings} satisfy
\begin{equation}\label{trr:eq:identity}
    \tfrac12\,\phi_X(e)+\tfrac14\,\phi_Z(e)+\tfrac14\,\phi_I(e)=[e=0],
\end{equation}
where $[\,\cdot\,]$ denotes the indicator ($1$ if true, $0$ otherwise).
Algorithm~\ref{alg-RR} draws $t\in\{X,Z,I\}^N$ with probability $w(t)=w_{t_1}\cdots w_{t_N}$, where
$(w_X,w_Z,w_I)=(\frac12,\frac14,\frac14)$. Writing $\mathcal L_X$, $\mathcal L_Z$ and $\mathcal L_I$ for the sets of
slots $l$ with $t_l=X$, $t_l=Z$ and $t_l=I$ (so $m=\abs{\mathcal L_X}$), multiplying Eq.~\eqref{trr:eq:identity} over
the slots gives, for every error pattern $y\in\{0,1,2\}^N$,
\begin{equation}\label{trr:eq:key}
    \sum_{t\in\{X,Z,I\}^N}w(t)\prod_{l=1}^{N}\phi_{t_l}(y_l)
    =\prod_{l=1}^{N}\Bigl(\tfrac12\,\phi_X(y_l)+\tfrac14\,\phi_Z(y_l)+\tfrac14\,\phi_I(y_l)\Bigr)
    =[y=0\cdots0].
\end{equation}
We write $\gp=(2+\sqrt2)/4$ and $\gm=(2-\sqrt2)/4$. A product over an empty set of slots is one.

\begin{lemma}[Fixed pattern and assignment]\label{trr:lem:fixed}
    Fix an error pattern $y\in\{0,1,2\}^N$ and an assignment $t\in\{X,Z,I\}^N$, and let slot $l$ apply the
    channel $G_{y_l}$, for $l=1,\dots,N$, with or without the twirl pair around it. Consider a run of
    Algorithm~\ref{alg-RR} with the assignment $t$, and let $\nu$ be the number of slots $l\in\mathcal L_X$ with $y_l=1$.
    \begin{enumerate}[label=\textup{(\roman*)},ref=\textup{(\roman*)},itemsep=0pt]
        \item\label{trr:it:Z} The outcome on the $Z$ line is $x_Z=\prod_{l\in\mathcal L_Z}\phi_Z(y_l)$ with certainty.
        \item\label{trr:it:X} If $y_l\in\{0,1\}$ for every $l\in\mathcal L_X$, the $X$ line ends in the state
              $Z^\nu T^{[m\text{ odd}]}\ket+$ (up to a phase). For even $m$ the outcome is $x_X=(-1)^\nu$ with certainty.
              For odd $m$ the outcome $x_X=-1$ has probability $\gm$ if $\nu$ is even and $\gp$ if $\nu$ is odd.
        \item\label{trr:it:flip} If $y_l=2$ for some $l\in\mathcal L_X$, then $x_X=\pm1$ with probability $\frac12$ each.
        \item\label{trr:it:E} In all cases $\E[Y]=\prod_{l=1}^{N}\phi_{t_l}(y_l)$.
    \end{enumerate}
\end{lemma}

\begin{proof}
    The twirl pairs can be ignored, because every twirl pair leaves each of $G_0$, $G_1$, $G_2$ unchanged
    (Appendix~\ref{app:twirl}). Every slot acts only on the qubit routed into it, and the gates $S^\dagger$ act only on the
    $X$ line, so no operation couples two lines; the state stays a product, and the outcome on a line depends only on the
    channels applied to that line.

    \ref{trr:it:Z} The $Z$ line starts in $\ketbra{0}{0}$. The gates $T$ and $ZT$ are diagonal, so $G_0$ and $G_1$ map
    $\ketbra{j}{j}$, $j\in\{0,1\}$, to itself, and $G_2$ maps it to $X\Delta(\ketbra{j}{j})X=\ketbra{j\oplus1}{j\oplus1}$. The line ends in a
    basis state whose bit is the parity of the number of $l\in\mathcal L_Z$ with $y_l=2$, and the outcome of $Z$ is
    $\prod_{l\in\mathcal L_Z}\phi_Z(y_l)$ with certainty.

    \ref{trr:it:X} All operations on the $X$ line are diagonal unitaries, $Z^{y_l}T$ for $l\in\mathcal L_X$ and the power
    of $S^\dagger$. Diagonal matrices commute, so the final state is
    $(S^\dagger)^{\lfloor m/2\rfloor}Z^\nu T^m\ket+=Z^\nu T^{\mu}\ket+$ with $\mu=[m\text{ odd}]$, by $T^2=S$. For
    $\mu=0$ this is $\ket+$ or $\ket-$, so $x_X=(-1)^\nu$. For $\mu=1$, $\bra+T^\dagger XT\ket+=\Re\,\omega=1/\sqrt2$ and
    $ZXZ=-X$, so the mean of $x_X$ is $(-1)^\nu/\sqrt2$ and $x_X=-1$ has probability $\frac12(1-(-1)^\nu/\sqrt2)$.

    \ref{trr:it:flip} Before the first slot $l^*\in\mathcal L_X$ with $y_{l^*}=2$ the line has undergone only conjugations
    by diagonal unitaries, which keep the diagonal $(\frac12,\frac12)$ of $\ketbra{+}{+}$. The dephasing in slot $l^*$ gives
    $\Id/2$, which every later unital operation keeps.

    \ref{trr:it:E} In case~\ref{trr:it:X}, $\E[x_X]=(-1)^\nu\sqrt2^{\,-\mu}=\sqrt2^{\,-\mu}\prod_{l\in\mathcal L_X}\phi_X(y_l)$;
    in case~\ref{trr:it:flip}, $\E[x_X]=0$ and the product contains $\phi_X(2)=0$. Since $x_Z$ is fixed,
    $\E[Y]=\sqrt2^{\,\mu}x_Z\E[x_X]=\prod_{l\in\mathcal L_Z}\phi_Z(y_l)\prod_{l\in\mathcal L_X}\phi_X(y_l)$, and the
    factors $\phi_I(y_l)=1$ of the idle line complete the product.
\end{proof}

\begin{proof}[Proof of Theorem~\ref{thm:trr}]
    A run of Algorithm~\ref{alg-RR} has twirled slots as in Section~\ref{sec:twirl} and outcome $o=(t,x_X,x_Z)$. By
    Eq.~\eqref{eq:opread}, $\E[Y]=\sum_yq_y\E_y[Y]$, where $\E_y$ is the expectation in a run
    on the product network $\Gy$. In such a run $t$ is drawn with probability $w(t)$, and given $t$ the expectation of
    $Y$ is $\prod_l\phi_{t_l}(y_l)$ by Lemma~\ref{trr:lem:fixed}\ref{trr:it:E}. Averaging over $t$ via
    Eq.~\eqref{trr:eq:key} gives $\E_y[Y]=[y=0\cdots0]$, so $\E[Y]=q_{0\cdots0}=F(R)$ by Lemma~\ref{lem:twirl}.

    Because the $k$ runs use fresh, independent copies of $R$~\ref{ass:fresh}, independent assignments and twirl bits,
    and no operations coupling different runs, the operator $\Theta_{(o_1,\dots,o_k)}$ in the generalized Born rule~\eqref{eq:born} factors
    across $J_R^{\otimes k}$ (Section~\ref{sec:goal}). The outputs $Y_1,\dots,Y_k$ are therefore independent, with mean
    $F(R)$ and values in $[-\sqrt2,\sqrt2]$. Hoeffding's inequality~\cite[Theorem~2.2.6]{Vershynin} (intervals of length
    $2\sqrt2$, deviation $k\eps$) gives
    $P_{R^{\otimes k}}(\hat F-F(R)\ge\eps)\le\exp(-2k^2\eps^2/(8k))=\exp(-k\eps^2/4)$ and the same bound for
    $F(R)-\hat F\ge\eps$; together,
    $P_{R^{\otimes k}}(\abs*{\hat F-F(R)}\ge\eps)\le2\exp(-k\eps^2/4)\le\lambda$ for $k\ge4\ln(2/\lambda)/\eps^2$.
\end{proof}

\begin{proof}[Proof of Corollary~\ref{cor:shots}]
    Taken alone, each shot implements one run of Algorithm~\ref{alg-RR} (with twirled slots as in Section~\ref{sec:twirl})
    on a fresh copy of $R$~\ref{ass:fresh} that receives no information about the circuit's choices~\ref{ass:side}. By
    the first part of the proof of Theorem~\ref{thm:trr}, every shot output satisfies $\E[Y]=F(R)$. Let
    $\bar Y_1,\dots,\bar Y_M$ be the circuit means, where $\bar Y_c$ is the mean of the $s$ outputs of circuit $c$, so
    that $\hat F=(\bar Y_1+\dots+\bar Y_M)/M$; then every $\bar Y_c\in[-\sqrt2,\sqrt2]$ satisfies $\E[\bar Y_c]=F(R)$,
    and $\E[\hat F]=F(R)$ by linearity. Viewing each $s$-shot circuit as one experiment on $R^{\otimes s}$, the $M$
    circuits use independent assignments and twirl bits, independent copies of $R$, and no operations
    coupling different circuits; hence Eq.~\eqref{eq:born} across $J_R^{\otimes Ms}$ makes $\bar Y_1,\dots,\bar Y_M$
    independent, just as in the proof of Theorem~\ref{thm:trr}. Applying Hoeffding's
    inequality~\cite[Theorem~2.2.6]{Vershynin} to $\bar Y_1,\dots,\bar Y_M$ in place of $Y_1,\dots,Y_k$ gives
    $P_{R^{\otimes Ms}}(\abs*{\hat F-F(R)}\ge\eps)\le2\exp(-M\eps^2/4)\le\lambda$ for $M\ge4\ln(2/\lambda)/\eps^2$.
\end{proof}

\section{Proof of Theorem~\ref{thm:estlower}}\label{app:rates}
Here we present the proof of Theorem~\ref{thm:estlower}.

The networks $R_p$ are those of Eq.~\eqref{eq:TZT}. To distinguish $R_p$ from $R_{p'}$, a procedure performs $k$ runs and
names one of the two; $\eI$ is the probability of naming $R_{p'}$ when the network is $R_p$, and $\eII$ that of naming
$R_p$ when it is $R_{p'}$. Let $\mathcal P$ and $\mathcal P'$ be the corresponding distributions of its record $h$. For two
distributions $P$, $Q$ on the same finite set, the Bhattacharyya coefficient is $\BC(P,Q)=\sum_h\sqrt{P(h)\,Q(h)}$, and
the total variation distance is $\mathrm{TV}(P,Q)=1-\sum_h\min\bigl(P(h),Q(h)\bigr)$~\cite[Eq.~(7.3)]{PolyanskiyWu}.
By Le Cam's bound~\cite[Theorem~7.7(a), Eq.~(7.19)]{PolyanskiyWu} and
$\mathrm{TV}\le\sqrt{1-\BC^2}\le1-\frac12\BC^2$~\cite[Eq.~(7.22)]{PolyanskiyWu},
\begin{equation}\label{ra:eq-errors}
    \eI+\eII\;\ge\;\sum_h\min\bigl(\mathcal P(h),\mathcal P'(h)\bigr)\;=\;1-\mathrm{TV}(\mathcal P,\mathcal P')\;\ge\;\tfrac12\,\BC(\mathcal P,\mathcal P')^2 .
\end{equation}

\begin{lemma}[Many copies]\label{ra:lem-copies}
    Let $0\le p,p'\le1$, and consider any quantum procedure that uses $k$ fresh, independent copies of a network once each,
    with arbitrary operations, ancillas, measurements at any time, operations adapted to earlier outcomes and quantum
    memory kept between runs. Let $\mathcal P$ and $\mathcal P'$ be the distributions of its record when every copy is
    $R_p$, and when every copy is $R_{p'}$. Then
    \begin{equation}\label{ra:eq-mixture}
        \mathcal P=\sum_{K\subseteq\{1,\dots,k\}}p^{\abs{K}}(1-p)^{k-\abs{K}}\,P_K,
    \end{equation}
    where $P_K$ is the record distribution (independent of $p$) when the copies in $K$ are $\TN$ and the others $\ZTN$.
    Moreover, $\BC(\mathcal P,\mathcal P')\ge\bigl(\sqrt{p\,p'}+\sqrt{(1-p)(1-p')}\bigr)^{k}$, and if the procedure
    names one of $R_p$ and $R_{p'}$, then
    \begin{equation}\label{ra:eq-copies-err}
        \eI+\eII\;\ge\;\tfrac12\Bigl(\sqrt{p\,p'}+\sqrt{(1-p)(1-p')}\Bigr)^{2k} .
    \end{equation}
\end{lemma}

\begin{proof}
    By the generalized Born rule~\eqref{eq:born}, extended from $R^{\otimes k}$ (Section~\ref{sec:goal}) to $k$ independent networks
    $R^{(1)}\otimes\cdots\otimes R^{(k)}$ with Choi operator $J_{R^{(1)}}\otimes\cdots\otimes J_{R^{(k)}}$
    (see~\cite[Eq.~(38)]{CDP}), the probability $\Tr\bigl[(J_{R^{(1)}}\otimes\cdots\otimes J_{R^{(k)}})\Theta_h^\top\bigr]$
    of a record $h$ is multilinear in the Choi operators of the $k$ copies. Expanding
    $J_{R_p}^{\otimes k}=\bigl(pJ_{\TN}+(1-p)J_{\ZTN}\bigr)^{\otimes k}$ therefore yields Eq.~\eqref{ra:eq-mixture}, where
    $P_K$ is the record distribution when the copies in $K$ are $\TN$ and the others $\ZTN$;
    writing $f(K)=p^{\abs{K}}(1-p)^{k-\abs{K}}$ and $f'(K)=p'^{\abs{K}}(1-p')^{k-\abs{K}}$, we have
    $\mathcal P=\sum_K f(K)P_K$ and $\mathcal P'=\sum_K f'(K)P_K$. For fixed $h$, the Cauchy--Schwarz inequality gives
    $\sum_K\sqrt{f(K)f'(K)}\,P_K(h)\le\sqrt{\mathcal P(h)\mathcal P'(h)}$; summing over $h$ gives
    $\BC(\mathcal P,\mathcal P')\ge\sum_K\sqrt{f(K)f'(K)}=\bigl(\sqrt{p\,p'}+\sqrt{(1-p)(1-p')}\bigr)^k$. Equation~\eqref{ra:eq-errors}
    then gives Eq.~\eqref{ra:eq-copies-err}.
\end{proof}

\begin{proof}[Proof of Theorem~\ref{thm:estlower}]
    By linearity of Eq.~\eqref{eq:fidelity} and $\operatorname{Tr}(J_{\TN}J_{\ZTN})=\abs*{\operatorname{Tr}(T^\dagger ZT)}^{2N}=\abs*{\operatorname{Tr}Z}^{2N}=0$,
    we have $F(R_p)=p$. The networks $R_{1/2-\eps}$ and $R_{1/2+\eps}$ thus have fidelities $\frac12\mp\eps$, and a
    procedure that solves the estimation task, followed by the rule ``name $R_{1/2-\eps}$ if $\hat F<\frac12$'',
    distinguishes them with both error probabilities at most $\lambda$. Lemma~\ref{ra:lem-copies} with $p=\frac12-\eps$,
    $p'=\frac12+\eps$ has base $\sqrt{1-4\eps^2}$, so $(1-4\eps^2)^k\le4\lambda$ and
    $k\ge L/\ln\frac1{1-4\eps^2}$. Since $4\eps^2\le\ln\frac1{1-4\eps^2}\le4\eps^2/(1-4\eps^2)$,
    this bound lies between $L(1-4\eps^2)/(4\eps^2)$ and $L/(4\eps^2)$.
\end{proof}

\section{Proof of Proposition~\ref{prop:pauli}}\label{app:pauli}

\begin{proof}[Proof of Proposition~\ref{prop:pauli}]
    The gate $U_b$ is a product of the gates $X$, $S$ and $Z$ on the qubit in its slot (Eq.~\eqref{eq:twirlpair}).
    Conjugation by $X$ or $Z$ maps every Pauli operator to itself up to a sign, so the unitary channels $X$ and $Z$
    commute with every Pauli channel, and the channel that follows $U_b$ commutes with $S$ by~\ref{ass:pauli}. This
    channel therefore commutes with $U_b$ and can be placed before it. Every slot then stands between the exact gates
    $U_b$ and $V_b$, and by~\ref{ass:pauli} neither the other operations of the tester nor any noise channel depends
    on the twirl bits. The derivation of Eq.~\eqref{eq:opread} uses the operations other than the twirl gates only
    through this property, so Eq.~\eqref{eq:opread} holds under~\ref{ass:pauli}. Applied to the outcomes
    $(t,x_X,x_Z)$ with a fixed assignment $t$, which has probability $w(t)$ for every network, it gives
    \begin{equation}\label{pn:eq:mix}
        \E[Y\mid t]=\sum_{y\in\{0,1,2\}^N}q_y\,\E_y[Y\mid t],
    \end{equation}
    where $q$ is the distribution of Lemma~\ref{lem:twirl} for $R$, and $\E_y[\,\cdot\mid t]$ is the expectation
    under~\ref{ass:pauli} in the run with assignment $t$, with the product network $\Gy$ in the slots and without the
    twirl gates, whose noise channels remain.

    We show $\E_y[Y\mid t]=\kappa(t)\prod_l\phi_{t_l}(y_l)$. Every noise channel applies a Pauli operator drawn at
    random, with probabilities that do not depend on $y$. Fix one Pauli operator for every channel. Conjugation by a
    Clifford gate maps Pauli operators to Pauli operators, so a Pauli operator inside a SWAP gate that is implemented
    by several Clifford gates can be moved after the SWAP gate, and one that separates a gate $H$ from the
    preparation or the measurement it serves can be moved to the other side of $H$. As in the proof of
    Lemma~\ref{trr:lem:fixed}, no operation then couples two lines. The $Z$ line stays in a basis state, which $G_2$
    and the Pauli operators $X$ and $XZ$ flip, so
    $x_Z=\alpha_Z\prod_{l\in\mathcal L_Z}\phi_Z(y_l)$ with a sign $\alpha_Z$ fixed by the Pauli operators. On the
    $X$ line, if $y_l\in\{0,1\}$ for all $l\in\mathcal L_X$, all operations are unitary; since $Z$ commutes with
    diagonal gates and commutes or anticommutes with Pauli operators, the final state is $Z^\nu\ket\psi$ up to a
    sign, where $\ket\psi$ is the final state for $y=0\cdots0$ with the same Pauli operators and $\nu$ is the number
    of $l\in\mathcal L_X$ with $y_l=1$. Hence
    $\E[x_X]=(-1)^\nu\bra\psi X\ket\psi=\alpha_X\prod_{l\in\mathcal L_X}\phi_X(y_l)$ with
    $\alpha_X=\bra\psi X\ket\psi$. If $y_l=2$ for some $l\in\mathcal L_X$, the state before the first such slot has
    the diagonal $(\frac12,\frac12)$, because diagonal gates and Pauli operators preserve it; the dephasing gives
    $\Id/2$, which every later operation keeps, so $\E[x_X]=0=\alpha_X\prod_{l\in\mathcal L_X}\phi_X(y_l)$. In both
    cases the mean of $Y$ is $\sqrt2^{\,[m\text{ odd}]}\alpha_X\alpha_Z\prod_l\phi_{t_l}(y_l)$, where $\alpha_X$
    and $\alpha_Z$ do not depend on $y$. Averaging over the Pauli operators gives
    $\E_y[Y\mid t]=\kappa'(t)\prod_l\phi_{t_l}(y_l)$ for some $\kappa'(t)$, and Eq.~\eqref{pn:eq:mix} for
    $R=\TN$, where $q_{0\cdots0}=1$, shows $\kappa'(t)=\kappa(t)$. For $y=0\cdots0$ the $X$ line applies only $T$,
    $S^\dagger$ and Pauli operators; moving the Pauli operators to the end with $XTX\propto T^\dagger$ and
    $XS^\dagger X\propto S$ gives $\ket\psi=PT^a\ket+$ up to a phase, with a Pauli operator $P$ and an integer $a\equiv m\pmod 2$.
    Hence $\alpha_X=\pm\Re\,\omega^a$, so $\sqrt2^{\,[m\text{ odd}]}\alpha_X\alpha_Z\in\{0,\pm1\}$ and $\kappa(t)$,
    its average, satisfies $\abs{\kappa(t)}\le1$. Since $\abs{x-\mu}\le1-\mu x$ for $x,\mu\in[-1,1]$, taking
    $x=\kappa(t)$ and $\mu=\bar\kappa$ and averaging over $t$ gives $\zeta\le1-\bar\kappa^2$.

    By Eq.~\eqref{pn:eq:mix}, $\E[Y\mid t]=\kappa(t)\sum_yq_y\prod_l\phi_{t_l}(y_l)$. The sum is
    $\E^{\mathrm{ex}}[Y\mid t]$ by Eq.~\eqref{eq:opread} and Lemma~\ref{trr:lem:fixed}\ref{trr:it:E}, which proves
    Eq.~\eqref{eq:pauli}. The average of $\E^{\mathrm{ex}}[Y\mid t]$ over $t$ is $F(R)$ by
    Theorem~\ref{thm:trr}, hence $\E[Y/\kappa(t)]=F(R)$ if $\kappa(t)\ne0$ for every $t$. The term $y=0\cdots0$
    contributes $\bar\kappa F(R)$ to $\E[Y]$, and
    $\sum_tw(t)\prod_l\phi_{t_l}(y_l)=0$ for $y\ne0\cdots0$ by Eq.~\eqref{trr:eq:key}, so
    \begin{equation*}
        \E[Y]-\bar\kappa F(R)=\sum_tw(t)\bigl(\kappa(t)-\bar\kappa\bigr)\sum_{y\ne0\cdots0}q_y\prod_l\phi_{t_l}(y_l),
    \end{equation*}
    where the inner sum has modulus at most $1-F(R)$ because $\abs{\phi_{t_l}(y_l)}\le1$; this gives the bound.
\end{proof}

\end{document}